\documentclass[letterpaper,twocolumn,10pt]{article}

\usepackage{usenix-2020-09}

\usepackage{lipsum}
\usepackage{tikz}
\usepackage{amsmath}
\usepackage{graphicx}
\usepackage{xspace,soul}
\usepackage{algorithmic}
\usepackage{tabularx}
\usepackage{harveyballs}
\usepackage{fancyhdr}
\usepackage{comment}
\usepackage{dblfloatfix}    
\usepackage{multirow}
\usepackage{subfigure}
\usepackage[utf8]{inputenc}
\usepackage[flushleft]{threeparttable}
\usepackage{longtable}
\usepackage{amssymb}
\usepackage{pifont}
\usepackage{xcolor}
\usepackage{tikz}
\usepackage{graphicx}
\usepackage{listings}
\usepackage{circledsteps}
\usepackage{array,booktabs}
\pgfkeys{/csteps/inner color=white}
\pgfkeys{/csteps/fill color=black}

\definecolor{codegreen}{rgb}{0,0.6,0}
\definecolor{codegray}{rgb}{0.5,0.5,0.5}
\definecolor{codepurple}{rgb}{0.58,0,0.82}
\definecolor{backcolour}{rgb}{0.95,0.95,0.92}

\definecolor{lightgray}{gray}{0.8}

\lstdefinestyle{mystyle}{
    backgroundcolor=\color{backcolour},   
    commentstyle=\color{codegreen},
    keywordstyle=\color{magenta},
    numberstyle=\tiny\color{codegray},
    stringstyle=\color{codepurple},
    basicstyle=\ttfamily\footnotesize,
    breakatwhitespace=false,         
    breaklines=true,                 
    captionpos=b,                    
    keepspaces=true,                 
    numbers=left,                    
    numbersep=5pt,                  
    showspaces=false,                
    showstringspaces=false,
    showtabs=false,                  
    tabsize=2
}
 
\def\BibTeX{{\rm B\kern-.05em{\sc i\kern-.025em b}\kern-.08em
    T\kern-.1667em\lower.7ex\hbox{E}\kern-.125emX}}

\newcommand{\system}{Javelin\xspace}

\begin{document}
\title{Turning a disability into an advantage: Zero-effort glycemic authentication for individuals with diabetes}

\author{
{\rm Hari Venugopalan}\\
hvenugopalan@ucdavis.edu\\
UC Davis
\and
{\rm Jun Min Kim}\\
jnmkim@ucdavis.edu\\
UC Davis
\and
{\rm Thomas Screven}\\
tsscreven@ucdavis.edu\\
UC Davis
\and
{\rm Zubair Shafiq}\\
zubair@ucdavis.edu\\
UC Davis
\and
{\rm Samuel T. King}\\
kingst@ucdavis.edu\\
UC Davis
}

\maketitle
\begin{abstract}

Most research in computer security for people with disabilities focuses on 
accessibility –- making sure that they have the same access to computer 
systems as people without disabilities. Inevitably, this work results in 
systems that are \emph{almost} as secure/usable. Our research asks a 
different question: Can we make computer systems \emph{more} secure for 
people with disabilities then they are for their non-disabled counterparts? 
Our core hypothesis is that we can take the uniqueness of an individual's 
disability and turn it into an advantage from a computer security perspective.

In this paper, we present \system, an authentication system for people living
with Type 1 Diabetes. People living with Type 1 Diabetes measure their body's 
glucose concentration using sensors and inject synthetic insulin using an 
insulin pump device. These subcutaneous medical devices produce glucose and 
insulin data that provides a window into human metabolism that usually only 
the pancreas can observe. \system uses this data to generate a fingerprint of 
the human that we use for authentication.

Our results show that this data has enough entropy to identify uniquely all 
8.4 million people living with Type 1 Diabetes. We create a model to identify 
people based on this data that has an accuracy of 93\%, while adapting to 
natural variations in human metabolism, behavior, and often-changing devices. 
\system provides zero-effort authentication by using the medical devices that 
people already wear automatically, and we demonstrate real-world 
applicability by integrating \system with the Signal app for authentication.

\end{abstract}
\section{Introduction}
Ensuring accessibility to all users is seldom taken into account as a design goal for security 
mechanisms\cite{boxer, rtcaptcha, abc_protocol}. As a result, mechanisms 
that are often trivial for the general population can be challenging for individuals 
with disabilities. Security mechanisms including passwords, CAPTCHAs and one-time codes
have been shown to pose barriers to individuals with visual impairments, 
mobility impairments, dyslexia, and so on \cite{disadvantaged_by_disability, disability_authentication}.

Prior research has predominantly centered around making
security experiences less cumbersome for individuals with
disabilities. Their goal is to reduce the friction faced by individuals with disabilities when 
compared to others. For example, Zhang et al., present WebAlly \cite{webally}, a system for 
individuals with visual impairments to seek assistance from their friends to solve visual 
CAPTCHAs. However, the authors acknowledge that ensuring the availability of timely 
assitance is challenging and hence, propose their system as a ``last resort'' option 
for individuals with visual impairments. Researchers have also explored the possibility
of using graphical passwords \cite{graphical_passwords} as an alternative to text 
passwords for individuals with dyslexia \cite{dyslexia_passwords}. They report that 
despite having potential, the lack of familiarity with graphical passwords made it 
difficult for participants to embrace them. 

We believe that the unique characteristics of disabilities provide valuable opportunities 
to enhance security. Our ambitious long-term goal is to leverage these characteristics to 
not only improve security for individuals with disabilities but to surpass the security 
available to the general population.

In this paper, we take a step towards our long-term goal by presenting \system, an 
automatic and zero-effort authentication system for individuals with Type-1 diabetes (T1D). 
T1D is recognized as a disability by the Americans with Disabilities Act \cite{ada_diabetes} 
where an individual's pancreas stops producing insulin. These individuals typically wear
two different subcutaneous medical devices at all times on their person: a continuous 
glucose monitor (CGM) to read the amount of glucose in their blood and an insulin 
pump to inject the required amount of insulin. These individuals often run closed-loop
automated insulin delivery system \cite{loop, openaps, glucos, omnipod} on their mobile phones 
to periodically (every 5 minutes) calculate insulin doses to be delivered by the pump
based on past insulin doses and current glucose readings from the CGM. \system repurposes 
these devices to automatically use an individual's insulin-glucose response as a 
glycemic fingerprint for biometric authentication. Crucially, \system only
requires users to wear their medical devices, which they would wear anyway to manage their
T1D, resulting in \system introducing zero effort for authentication.

\system extracts unique and stable glycemic fingerprints while overcoming changes in 
various real-world factors that influence an individual's glucose and insulin dynamics.
These factors include behavioral factors such as an individual's diet, the quality of their
sleep, the intensity of their exercise, their alcohol consumption etc that are likely
to change on a day-to-day basis. Changes in human physiology resulting from sickness, 
hormonal changes, changes in an individual's mental health etc also affect their glucose
levels and absorption. In addition to these factors, calibration errors emerging from
the physical characteristics of CGMs also likely to affect glucose readings. These 
errors are likely to affect the stability of glycemic fingerprints since individuals
periodically change their medical devices for optimal performance.

On data from 355 different individuals in the real world aggregated across 3 different datasets 
across 3 years, \system reports an average accuracy of 93\% in uniquely identifying 
individuals. We also integrate \system as part of the Signal app \cite{signal-ios} 
one individual's iPhone to allow them to authenticate themselves without passwords.

While glycemic fingerprints form the core of \system's authentication system, we also 
explore other ways to derive security-relevant data using the unique features of CGMs and 
insulin pumps. Examples of additional features include inducing errors intentionally in CGM 
readings, asking people to eat a small amount of fast-acting carbohydrates (e.g., a glucose 
tablet) to elicit a measured glycemic response, and identifying CGM devices uniquely. This 
exploration shows that there is broader potential in using medical devices for security and 
further demonstrates that the burden of T1D management can be transformed into a security 
advantage.

Our contributions include:
\begin{itemize}
    \item The design of a seamless authentication system for individuals with T1D to turn 
    their disability into an advantage.
    \item Analysis of the uniqueness and stability of various physiological, behavioral 
    and hardware features pertaining to individuals with T1D.
    \item An exploration of the opportunities and challenges presented by subcutaneous 
    medical devices for security.
\end{itemize}

\section{Background}
\label{sec:background}
In this section, we provide background information on T1D and the medical 
devices used in its management. 

T1D is a metabolic disorder where an individual's pancreas stops producing 
insulin, the hormone responsible for glucose absorption in their body. Thus, 
individuals with T1D compensate by injecting synthetic insulin. Precisely 
calculating insulin doses is important since incorrect doses can lead to a 
number of health complications to individuals including death \cite{cryer2012severe}. 
However, precise dosing is also difficult since these calculations are 
influenced by a large number of factors such as their food consumption, 
extent of physical activity, caffeine level, amount of sleep 
etc \cite{diatribe_42}.

\begin{figure}[t]
\centering
\includegraphics[width=\columnwidth]{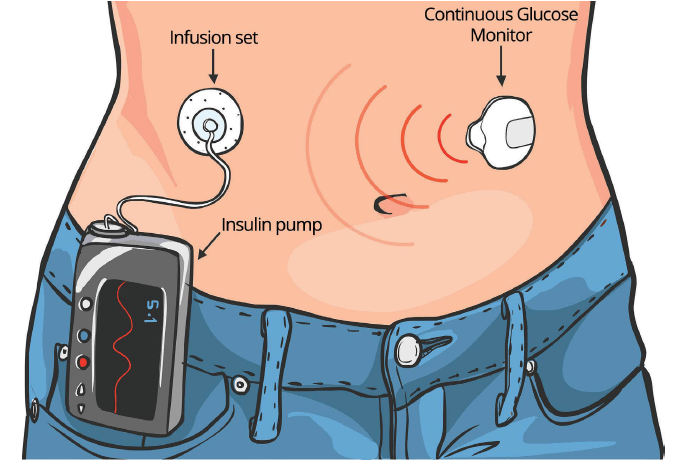}
\caption{Continuous glucose monitors (CGMs) and insulin pumps are 
subcutaneous medical devices worn by individuals to manage T1D. Image 
from umassmed.edu}
\label{fig:devices}
\hrulefill
\end{figure}

Individuals thus employ automated insulin delivery systems \cite{glucos, 
loop, openaps, omnipod} on their mobile phones to dose insulin for 
T1D management. These systems typically involve the interaction between 
three devices:

\textbf{CGM}. A subcutaneous continuous glucose monitor (CGM) on the individual
to read the concentration of glucose in their blood.

\textbf{Insulin Pump} A subcutaneous insulin pump to deliver insulin doses.

\textbf{Mobile phone} A mobile phone running closed-loop algorithms to 
communicate with the other devices over Bluetooth to calculate insulin doses. 

The automated insulin delivery system periodically runs the closed-loop 
algorithm on the phone (every 5 minutes) where it first obtains a new reading 
from the CGM, uses it in conjunction with past insulin doses and other parameters 
to calculate the amount to dose and issues commands to the pump. We show a 
visualization of an individual using these devices in Figure \ref{fig:devices}. 

The communication between these devices presents the opportunity to 
repurpose them for biometric authentication using the dynamics of 
glucose and insulin. As long as these dynamics are sufficiently unique 
across individuals and stable for the same individual, they can be used 
for authentication. The complexity in T1D management which is influenced
by the unique physiological and behavioral characteristics of individuals
indicates that these dynamics are likely to be unique. However, these 
characteristics also make it difficult to ensure stability since human
physiology and behavior could change on a day-to-day basis.  Additionally, 
individuals with T1D typically change their CGMs and pumps every few days
(no longer than 14 days) for practical safety reasons \cite{nih_cgm} such
as preventing skin infections \cite{skin_infection}. Thus, in addition to
physiology and behavior, the change in medical devices could also affect
stability.

In this paper, we describe our design and implementation of \system, 
a novel system that overcomes these challenges to provide secure
authentication for individuals with T1D without incurring effort
from them. 
\begin{figure}[t]
\centering
\includegraphics[width=\columnwidth]{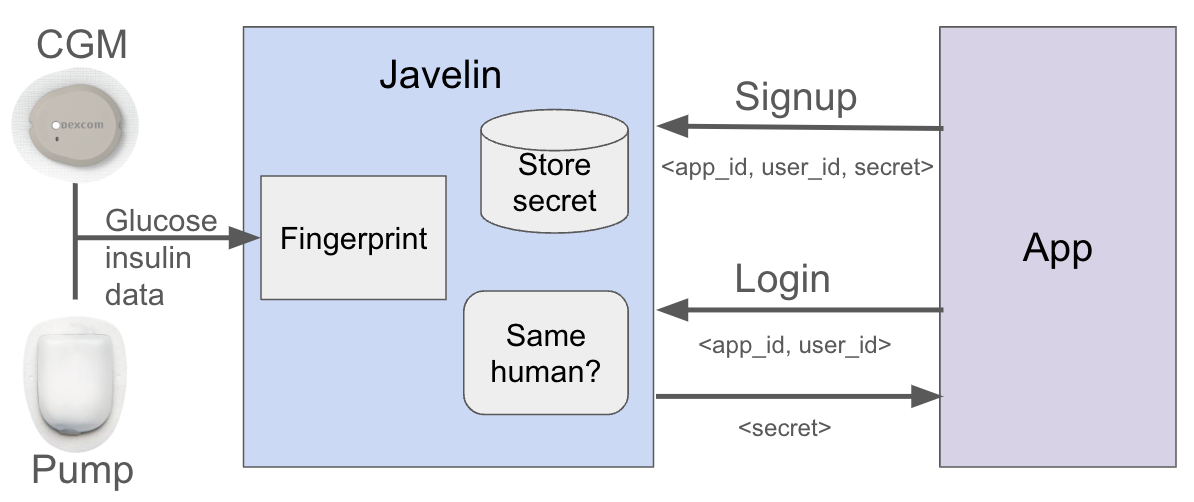}
\caption{\system's system workflow. \system allows individuals to directly 
login to apps (without having to enter passwords) if it can authenticate 
them using their glucose and insulin dynamics.}
\label{fig:overview}
\hrulefill
\end{figure}
\section{Overview}
\label{sec:overview}
In this section, we first outline the fundamental properties needed 
for the ideal glucose/insulin based authentication system. We then 
define our assumptions and goals with \system in our threat model.

\subsection{Fundamental properties required for authentication}
\label{sec:arch}
We describe the desired properties for authentication, both from
the perspective of an app running on an individual's phone and 
from the perspective of a system such as \system that provides the 
authentication.

An app running on an individual's phone requires two properties to 
authenticate them:

\begin{itemize}
    \item When an individual signs up for a new account with the app, the
    app supplies \system with a user ID and secret. The secret is
    app specific, and two examples are PIN codes and auth tokens.
    \item When an individual logs in to an existing account, the app provides
    \system with their user ID, and \system will return the secret if
    it is the same human.
\end{itemize}

 To authenticate an individual with an app, \system needs to ensure the
 following properties:
 \begin{itemize}
     \item \system needs to ensure that it (\system) is running on the
     same device (mobile phone) as the app seeking authentication.
     \item \system needs to uniquely name apps to prevent an app
     from highjacking another app.
     \item \system needs to identify the individual using their glycemic
     fingerprint, derived from glucose and insulin data.
 \end{itemize}

Figure \ref{sec:overview} shows an overview of \system's architecture. 
\system reads glucose and insulin data from CGM and insulin pump 
devices, which make up the fingerprint for the user. Apps can use 
\system to store secrets on signup and retrieve these secrets on login 
to authenticate. Section \ref{sec:design} describes our design and 
implementation in more detail.

\subsection{Threat Model}
\label{sec:threat}
In our threat model, we focus on individuals using automated insulin 
delivery systems to manage their T1D. Ideally, we envision 
operating system vendors such as Android and iOS to implement \system 
within the OS as part of their efforts to make their platforms more 
accessible \cite{android_a11y, ios_a11y}. 

In our threat model, we focus on adversaries who seek to impersonate 
other individuals. We assume that adversaries can tamper with their 
own CGMs and pumps to provide falsified readings to \system running 
on their phone. Adversaries may attempt to capture glucose readings and insulin doses from another individual to impersonate them.

We assume that adversaries cannot compromise another individual's medical devices to capture their readings since it would require them to be in close 
proximity to that individual. Crucially, we point out that it is difficult for adversaries to ensure that they can compromise an individual's medical devices since individuals periodically change their medical devices within a spanof two weeks. Adversaries would have to consistently stay in close 
proximity to compromise devices as and when they are changed, which is not practical. We assume that the medical device vendors are not malicious. We also assume that the Bluetooth communication 
channel between an individual's medical devices and their phone is secure 
\cite{bluetooth_security} thereby ensuring that the adversary cannot
use the communication channel to capture the individual's readings.

We assume that adversaries can capture readings from an individual's medical
devices by having the individual install an adversary-controlled app on their
phone. Adversaries can advertise their app as one helping with T1D 
management to have individuals install them on their phones. Once installed, 
the adversary's app can capture and relay the individual's CGM readings and 
insulin doses to the adversary.

Under this threat model, our goal is to allow individuals to authenticate
themselves  while preventing adversaries from impersonating them.
\section{Design}
\label{sec:design}
In this section, we first describe the design of the fingerprint
module which is at the heart of \system's design. The fingerprint
binds a biometric to an individual's mobile phone by uniquely 
identifying them from their glucose and insulin dynamics. We 
then, provide an end-to-end account of \system's operation
to combine a biometric with a possession factor for zero-efort
authentication.

\subsection{Fingerprint module}
\system's fingerprint module aims to uniquely identify individuals 
based on their CGM readings and insulin doses. Variations in glucose
and insulin readings over a sufficiently long period of time should
capture both behavioral and physiological characteristics of 
individuals. Accordingly, the fingerprint module uses 24 hours
worth of readings to identify individuals.

\begin{figure}[t]
\centering
\includegraphics[width=\columnwidth, height=5cm]{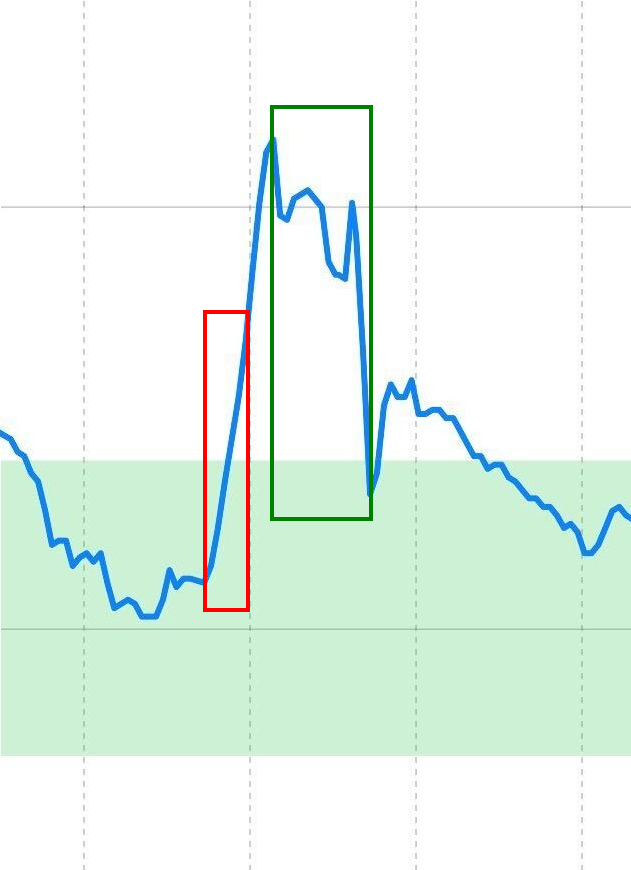}
\caption{The blue lines show glucose readings from the CGM captured by an app for
an individual with T1D. The region annotated with the red box captures information 
that the individual had recently consumed food and that the digestion process has 
started. The region annotated with the green box shows the subsequent absorption 
of glucose after digestion capturing information about their physiology.}
\label{fig:glucose_rise_fall}
\hrulefill
\end{figure}

\begin{figure*}[t]
\centering
\includegraphics[width=\textwidth, height=6cm]{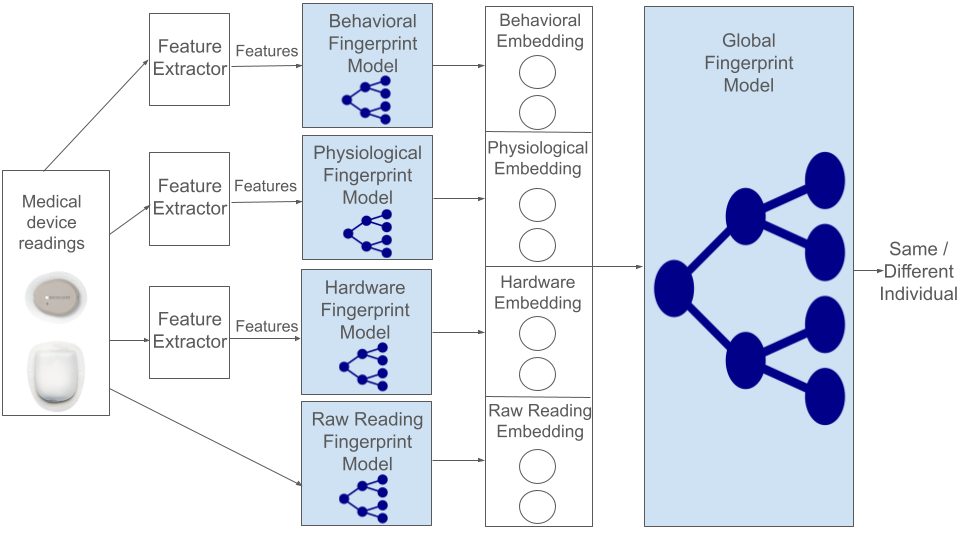}
\caption{This figure visualizes \system's ML pipeline to authenticate individuals 
with T1D. For reliable and robust authentication, \system decomposes authentication
with separate models to focus on behavior, physiology, hardware and raw readings from
medical devices. \system then combines predictions from each model with a global
fingerprint model to verify the identity of the individual.}
\label{fig:ml_pipeline}
\hrulefill
\end{figure*}

\subsubsection{Uniqueness and stability of glucose and insulin dynamics}
In this section, we demonstrate certain physiological and 
behavioral characteristics of individuals that can be captured
from 24 hours worth of their glucose and insulin readings. We
explain that while these characteristics present opportunities 
in terms being unique across individuals, they also introduce challenges
in being stable for the same individual.

A rise in glucose readings typically indicates that an individual 
recently had a meal and has started to digest food. The extent to 
which the glucose rises captures the amount of carbohydrates consumed
in their meal. Thus, glucose  readings capture information on an 
individual's behavior such as their eating habits. The red box in 
Figure \ref{fig:glucose_rise_fall} shows this rise in glucose as a 
result of eating food for an individual with T1D. Glucose and insulin 
readings also reflect other forms of user behavior such as sleep, 
exercise etc.

The rising glucose readings from digestion will gradually drop once 
the individual is done digesting food since digestion results in 
glucose being absorbed by the body. This dropping of glucose levels 
captures characteristics of an individual's physiology including
the amount of insulin retained by their body, their sensitivity 
to insulin etc. The closed-loop algorithms used by automated 
insulin delivery systems calculate insulin doses by taking 
these characteristics into account. Thus, glucose readings and
insulin doses also capture characteristics of an individual's
physiology. We annotate this behavior for an individual with 
T1D with the green box in Figure \ref{fig:glucose_rise_fall}.

In addition to behavioral and physiological characteristics,
glucose readings are also likely to capture hardware 
characteristics of CGMs. The internal operation of CGMs 
is similar to that of motion sensors, with readings capturing 
characteristics of process variation during a CGM's 
manufacture \cite{sensorid, cgm_calibration, cgm_calibration_overview}.

While the behavioral, physiological and hardware characteristics 
are likely to be unique for different individuals, they also 
fluctuate for the same individual. These fluctuations make
it challenging to re-identify them. An individual's diet or 
exercise pattern is prone to change based on several factors 
such as work, vacation etc. A human's physiology is also prone 
to change as a result of sickness, hormonal changes etc. For 
example, an individual becomes less sensitive to individual 
when they are ill \cite{sensitivity_sickness}. Hardware 
characteristics will periodically change when individuals 
change their CGMs (Section \ref{sec:background}). \system
uses a novel ML-centric approach to account for these 
fluctuations and reliably identify individuals.

\begin{figure*}[t]
    \centering
    \small
    \begin{tabular}{|c|c|c|}
      \hline
          {\bf Feature} & {\bf Feature} & {\bf Explanation} \\
          {\bf name} & {\bf type} & {\bf} \\
          \hline
          {Added glucose} & {Behavioral} & {Captures the Amount of glucose added from food.}\\
          {} & {} & {Captured over varying interval sizes \cite{glucos}.}\\ \hline
          {Time-In-Range} & {Behavioral} & {Captures the proportion of time spent at} \\
          {} & {} & {recommended glucose levels \cite{journal_glycemic_targets}.}\\ \hline
          {Time-Above-Range} & {Behavioral} & {Captures the proportion of time spent above} \\
          {} & {} & {recommended glucose levels \cite{journal_glycemic_targets}.}\\ \hline
          {Time-Below-Range} & {Behavioral} & {Captures the proportion of time spent below} \\
          {} & {} & {recommended glucose levels \cite{journal_glycemic_targets}.}\\ \hline
          {Deviation between projected change in glucose based on} & {Behavioral} & {Captures fluctuations in insulin sensitivity due to exercise.} \\
          {insulin doses delivered and actual change in glucose} & {} & {Captured over varying interval sizes \cite{glucos}.}\\ \hline
          {Insulin on board} & {Physiological} & {Captures the amount of residual insulin}\\
          {} & {} & {in the body \cite{}.}\\ \hline
          {Insulin sensitivity}  &  {Physiological} & {Captures the amount of glucose removed}\\ 
          {} & {} & {per unit of insulin \cite{insulin_guidelines}.}\\ \hline
          {Basal insulin} & {Physiological} & {Captures the amount of insulin required to cover for}\\
          {} & {} & {background glucose production \cite{insulin_guidelines}.}\\ \hline
          {Difference between successive glucose readings} & {Hardware} & {Inspired from prior research on motion sensors \cite{sensorid}.} \\ \hline
          {Difference between the difference between} & {Hardware} & {Inspired from prior research on motion sensors \cite{sensorid}.} \\
          {successive glucose readings} & {} & {} \\ \hline
          {Median glucose readings} & {Hardware} & {-} \\ \hline
    \end{tabular}
    \caption{Description of different behavioral, physiological 
    and hardware features extracted from glucose and insulin 
    readings. \system feeds these features to different models to
    reliably identify individuals.}
    \label{fig:feature_desc}
    \hrulefill
\end{figure*}

\subsubsection{ML architecture}
To reliably identify individuals, we use the insight that 
significant changes to behavior, physiology and hardware are 
unlikely to happen at the same time. Accordingly, we design
\system to incorporate 4 different ML models to identify 
individuals: a model to extract the behavioral fingerprint of
an individual, a model to extract the physiological fingerprint
of an individual, a model using to extract the hardware fingerprint
of an individual's CGM and a model to extract a fingerprint from 
raw CGM readings and insulin doses. We train each model to produce 
fixed-length embeddings \cite{facenet} that capture the 
corresponding characteristics as fingerprints for each individual. 
We then train a global model that identifies individuals by taking 
the combined fingerprint embedding as input. \system's key novelty
lies in its approach to decompose the problem of identifying 
individuals with T1D to the problem of identifying individuals 
with T1D based on the characteristics of their behavior, physiology
and hardware. 

When an app seeks to authenticate an individual, \system first 
extracts the relevant behavioral, physiological and hardware features 
from the most recent 24 hours worth of glucose readings and insulin doses.
We use an individual's insulin sensitivity (the amount of glucose removed
per unit of insulin), basal insulin (the amount of insulin required to
consume the background glucose produced by the body for energy) and the
amount of residual insulin retained in their body as physiological features.
We use heuristics from prior research to compute these features from their
insulin doses \cite{insulin_guidelines}. Over the course of 24 hours,
we use CGM readings to compuet the proportion of time spent in different 
glycemic ranges \cite{journal_glycemic_targets} as behavioral features 
since they capture the extent to which individuals exercise control
over their T1D. We also draw from prior research to calculate rise
in glucose from digestion and fluctuations in insulin sensitivity
from exercise as behavioral features \cite{glucos}. Lastly, we 
compute the difference between successive CGM readings to 
capture differences in calibration across CGMs as hardware
features \cite{sensorid}. 

\system then uses the extracted features to run inference on each 
of the 4 models to extract their fingerprint embeddings and then 
runs inference on the concatenated embeddings against the global 
model to check if the readings correspond to the expected individual. 
Our results show that decomposing ML with this architecture 
results in higher accuracy when identifying individuals (Section 
\ref{sec:decomp_eval}). 
Figure \ref{fig:feature_desc} summarizes the different features 
used by each model and Figure \ref{fig:ml_pipeline} visualizes 
our ML architecture.

\subsubsection{ML models}
\label{sec:ml_models}
The behavioral, physiological, and hardware features we extract 
are inherently time series. Consequently, all our models use 
one-dimensional convolutional neural networks (1D CNNs) to 
effectively capture the temporal dependencies within the data.
In this section, we describe two different ways to train these
models, focusing on their pros and cons.

\textbf{Simple binary classification}
A simple approach would involve training separate models for
each individual that take in readings from the subcutaneous
medical devices (along with the other extracted features) and
predict if they capture the glycemic fingerprint of that
individual \cite{demicpu, brainwave}. As a standard binary 
classification model, this approach would have lesser dependence 
on data. However, this approach would require re-training models 
whenever new individuals start using \system. Even in the absence 
of new users, this approach would require re-training models 
whenever users change CGMs in order to reliably capture their 
hardware fingerprint. Crucially, having to re-train models 
is dangerous since it introduces avenues for data poisoning.

\textbf{Pairwise binary classification}
Using pairwise binary classification would require only one 
model for all users. With this approach, the model would 
predict if two different traces of readings from the medical 
devices capture the same glycemic fingerprint \cite{facenet, 
drawnapart, noiseprint, aragorn}. Thus, the readings extracted
when an individual signs up with an app would be compared 
against the readings extracted when they login to check if 
they capture the same glycemic fingerprint. Once a model has
been trained across a large set of individuals and their CGMs,
it would not have to be retrained even when new individuals
start using \system or when individuals change their CGMs.
Pragmatically, this approach would be more scaleable and 
less prone to data poisoning when compared to the
other approach.

In most of our experiments, we present results from models
based on the simpler approach due to scarcity of data. However,
we also present results with lower but acceptable fingerprint 
accuracy using the pairwise approach. Importantly, we demonstrate
an improvement in accuracy with the pairiwse approach when 
including data from more individuals for training. This 
indicates that using the pairwise approach with \system would 
attain good accuracy when used in production after training on 
data from a large group of individuals.

\subsection{End-to-end operation}
In this section, we first describe \system's end-to-end operation 
to provide secure, zero-effort authentication for individuals to 
login to apps on the mobile phone they use to manage their T1D 
(as well as apps on other devices). We then describe ways in which
this operation thwarts adversaries from impersonating an individual.

 \subsubsection{\system operation with the correct individual}
From a high-level, \system combines a possession factor with a 
biometric for authentication. \system repurposes the mobile phone 
used by an individual to manage their T1D as a possession factor 
by binding their credentials on all apps with that phone using 
a unique identifier (a \system ID). Further, \system also ensures 
that the mobile phone is currently possessed by the correct 
individual and no one else using their glycemic fingerprint 
as a biometric.

Thus, \system essentially operates as a secure and easy-to-use
authenticator for individuals with T1D. \system provides security
in that it binds a biometric extracted from subcutaneous medical
devices to the individual's mobile phone. The biometric capturing
internal body mechanisms for authentication provides strong 
security since subcutaneous medical devices currently provide
the only reliable avenue to capture them. As a result, there are no
other avenues for data pertaining to these mechanisms to be
leaked or stolen. The subcutaneous nature of the biometric 
also makes it easy to use since individuals do not have to 
perform actions other than wearing the subcutaneous sensor, 
which they would wear anyway. These properties
set \system apart from other authenticators that do not bind
biometrics and also require user interaction \cite{duo_mobile, 
google_authenticator}. We now enumerate through various 
end-to-end scenarios with legitimate individuals including
certain corner cases where \system has to provide 
individuals with avenues to transfer their authentication
data and credentials across devices to ensure zero-effort
authentication. While these avenues also present adversaries
with opportunities to compromise \system, we show that \system
can be combined with standard authenticator recovery mechanisms
to overcome them.

\textbf{Happy path} This captures the most common scenario with
\system. Whenever an individual signs up with an app on 
their phone, \system maps the individual's identity on the app 
(their user ID) with the \system ID on their phone. Later, when 
the individual seeks to login to the app on their phone, \system 
verifies that they are logging in with the same phone they use
to manage their T1D as a possession factor and also verifies
that it is the correct individual interacting with the phone
using the glycemic fingerprint from their most recent 24 hours
of glucose and insulin readings as a biometric. If the individual 
seeks to login to a different device, the other device first 
communicates with their mobile phone running \system to verify 
possession \cite{soundproof, proximity-proof} and then invokes 
\system on that phone to verify the most recent biometric.

\textbf{New phones} We first discuss the scenario when an individual seeks to 
use a new phone to manage their T1D while they are still in possession 
of their old phone. We then discuss the scenario when an individual seeks 
to  use a new phone when they've misplaced or broken their old phone. 

We use standard mechanisms provided by operating system vendors to 
transfer all state across phones including all data used for 
authentication including their \system ID \cite{ios_quickstart}. 
Upon completion of this transfer, the individual continues the 
happy path operation on their new phone.

In a rare corner case where an individual seeks to use a new phone to 
manage their T1D when their old phone is inaccessible (having been 
broken or misplaced), \system provides individuals with three different 
options to retrieve their state and \system ID on their new phone. First, 
in case the individual's new phone has the same OS vendor as their old 
phone (e.g., both phones are iPhones), \system uses OS-level credentials 
(e.g., Apple ID) to retreive their state and \system ID on their new phone.
Upon retrieving state, the individual continues to use the happy path operation on their new phone. We note that the option of using OS-level credentials is feasible to restore \system state since we envision \system being developed by the OS vendors. We discuss ways in which \system thwarts adversaries who have stolen an individual's OS-level credentials in the next section.

Second, in a more extreme corner case, where an individual seeks to 
change OS vendors on their new phone when their old phone is 
inaccessible (e.g., the individual's old phone was an iPhone but new 
phone is Android), \system allows the individual to use 
\system-specific credentials to transfer all state to their
new phone. \system cannot use OS-level credentials in this case since they would be different across OS vendors. 

Lastly, in the most extreme corner case where an individual seeks to change OS vendors and is unable to provide \system-specific credentials, \system assigns a new \system ID to the individual after the first 24 hours of using the new 
phone to ensure that there are sufficient glucose and insulin readings for operation. Individuals will have to enter their passwords to use apps for the first 24 hours in this case. Individuals will also have to enter their passwords
when they login to apps for the first time on their new phone in order to bind their \system ID with their app credentials.

\subsubsection{\system operation with adversaries}
In this section, we describe different attacks that adversaries can launch to
to impersonate individuals with T1D and how \system is robust to such attacks.

\textbf{Adversary with stolen mobile phone} An adversary who has managed to steal 
an individual's phone will fail at impersonating them since they will not be in a 
position to  generate the required glycemic fingerprint to satisfy the biometric. 
Unless the adversary has managed to capture the individual's glucose and insulin 
readings, any attempts to generate these readings will result in them failing to 
impersonate the individual.

\textbf{Adversary who tampers with their own medical devices} This scenario covers
adversaries who can tamper with the readings from their CGM and insulin pump
to mimic those of an individual they seek to impersonate. These adversaries 
have managed to previously capture readings from an individual and intend to
use these readings to impersonate them. These adversaries may either directly
replay the individual's readings or build a mathematical model of the individual's
glucose and insulin dynamics and generate readings based on this model. 

In either case, the adversary's impersonation attempts will fail since the
adversary won't be able to prove possession of the device that is bound
to the individual's \system ID.

\textbf{Adversaries with access to an individual's OS-level credentials} An 
adversary who has managed to steal an individual's OS-level credentials could
provide these credentials to transfer all of \system's state including the 
\system ID of that individual to a phone that is under the adversary's control.
This adversary attempts to abuse the capabilities provided by \system to allow
individuals to change phones. Upon binding the individual's \system ID to their 
own phone, the adversary could tamper with their medical devices to impersonate 
the individual.

\system can trivially thwart such attacks using existing mechanisms where it sends 
a notification to the individual on their current phone to annul the request to 
transition to a new phone. Apps such as Gmail currently use such mechanisms when 
they suspect account takeover. In case of a legitimate use-case where an individual 
has broken or misplaced their phone, they will not respond to this notification 
resulting in \system continuing to execute the transition. In case of an adversary 
forcing the transition, the individual would respond to the notification thereby 
cancelling the transition of state to the adversary's phone. The same mechanism 
also thwarts adversaries who have stolen an individual's \system-specific credentials.

\textbf{Adversaries with stolen mobile phone and stolen OS-level credentials}
An adversary who has stolen an individual's mobile phone and has access to their
credentials can forcibly transfer the individual's authentication data and \system ID
to an attacker controlled phone. However, adversaries will still fail to impersonate unless
they can also generate the required glycemic fingerprint to satisfy the biometric.

\textbf{Adversary with stolen mobile phone who can also tamper with their own medical devices}
\system cannot protect against an extreme scenario where an adversary has managed to steal 
an individual's phone and can tamper with their own CGM and pump to impersonate the individual.
\system can thwart adversaries who attempt direct replays using certain liveness checks
enabled by the use of subcutaneous medical devices (discussed in Section \ref{sec:liveness}). 
However, \system cannot protect against an adversary who has an individual's phone and can
generate readings based on a mathematical model of the individual's glucose and
insulin dynamics. Even with liveness checks, such an adversary can ensure that they
produce readings that contain the individual's glycemic fingerprint while also
responding to the liveness check.

\subsection{Implementation}
Ideally, we envision OS developers such as iOS to implement \system within
the operating system (Section \ref{sec:threat}). However, we implement 
\system as an authentication app on an iPhone since iOS does not provide 
mechanisms to modify the OS. In this section, we elaborate on the details 
of our implementation to show how it comes close to achieving the same 
properties as an implementation within the OS.

Per our discussion in Section \ref{sec:arch}, \system has the following requirements
to allow individuals to authenticate themselves with apps on their phone:
(1) \system needs ensure that it is being executed on the same device running
the app, (2) \system needs a mechanism to communicate with the app to issue
authentication tokens, (3) \system needs a mechanism to uniquely name apps 
to prevent apps from highjacking tokens issued to other apps, and (4) \system
needs a mechanism to bind the data it uses for authentication with OS-level
credentials to ensure that users can smoothly transition to using new 
devices.

\begin{figure}[t]
\centering
\includegraphics[width=0.75\columnwidth]{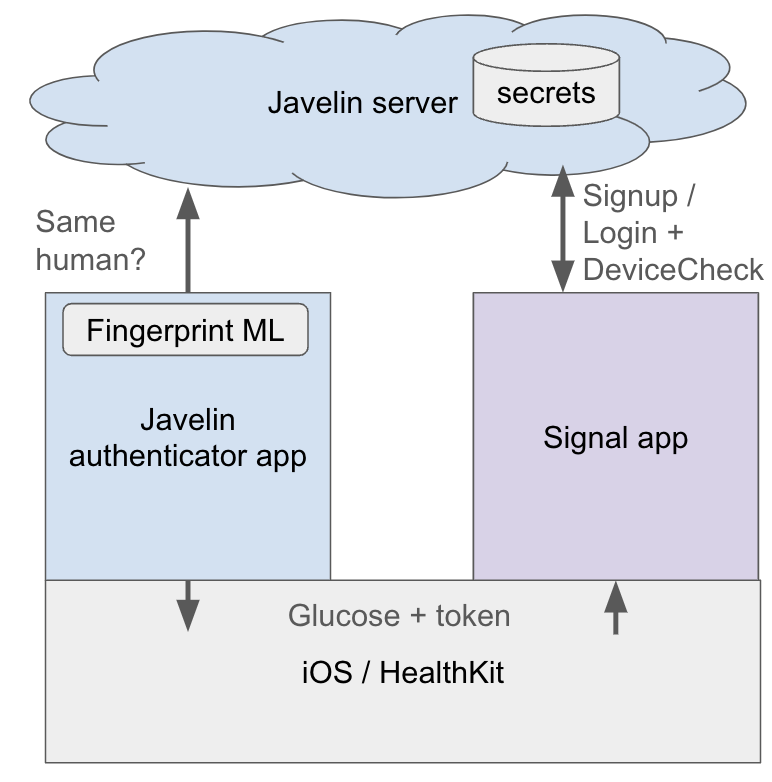}
\caption{This figure shows an overview of our implementation. \system uses an app to collect glucose and insulin data, and to run the ML model for determining if it is the same individual. The \system app communicates with the Signal app asynchronously through HealthKit. The Signal app uses the \system server for realtime APIs. Importantly, the execution of the \system authenticator app and the Signal app are decoupled -- these two apps run independently.}
\label{fig:implementation}
\hrulefill
\end{figure}

While an implementation within the OS can trivially ensure these properties,
implementing \system as an a separate app poses additional challenges. 
Concretely,
these challenges stem from iOS not providing mechanisms for inter-process communication
across apps on the same device. Figure \ref{fig:implementation} shows an overview of our implementation. However, Apple's HealthKit API \cite{healthkit}
allows apps running on the same device to communicate with each other to share
health data. Since \system uses health data for authentication, in our implementation,
we use HealthKit to ensure that \system runs on the same device as the other app and
to issue TOTP-like tokens to the other app. We also HealthKit to to bind the data used
by \system for authentication. Lastly,
we use Apple's DeviceCheck API \cite{devicecheck} API to name apps and prevent them
from highjacking credentials. 

Thus, although we cannot implement \system within iOS, we shows ways to use existing 
APIs in iOS to ensure that we can get close to such an implementation using a separate
app. 

One of the authors of this paper has T1D. We modified the source code of the Signal app to have it communicate with
the \system authenticator app based on this implementation to have them login using their glucose and insulin dynamics.
\section{Security mechanisms enabled by subcutaneous medical devices}
In this section, we discuss other security mechanisms that are enabled
by the use of subcutaneous medical devices. We focus on two specific
mechanisms: liveness checks and hardware fingerprints.

\subsection{Liveness detection}
\label{sec:liveness}
Liveness checks aim to detect automation and replays by posing a challenge to
an individual and checking for a specific response. For example, rtCaptcha \cite{rtcaptcha} 
incorporates liveness checks that require individuals to perform tasks during authentication 
(such as reading aloud specific text). Upon detecting the individual's response to the 
liveness check, rtCaptcha can ensure that it obtained live readings from the individual
rather than a replay of previously captured readings. In this section, we 
discuss certain low-effort liveness challenges that can be posed to 
individuals with T1D. Responding to these challenges result in specific
responses being observed in glucose readings, resulting in subcutaneous
sensors being used to ensure live CGM and insulin readings.

\begin{figure}[t]
\centering
\includegraphics[width=\columnwidth]{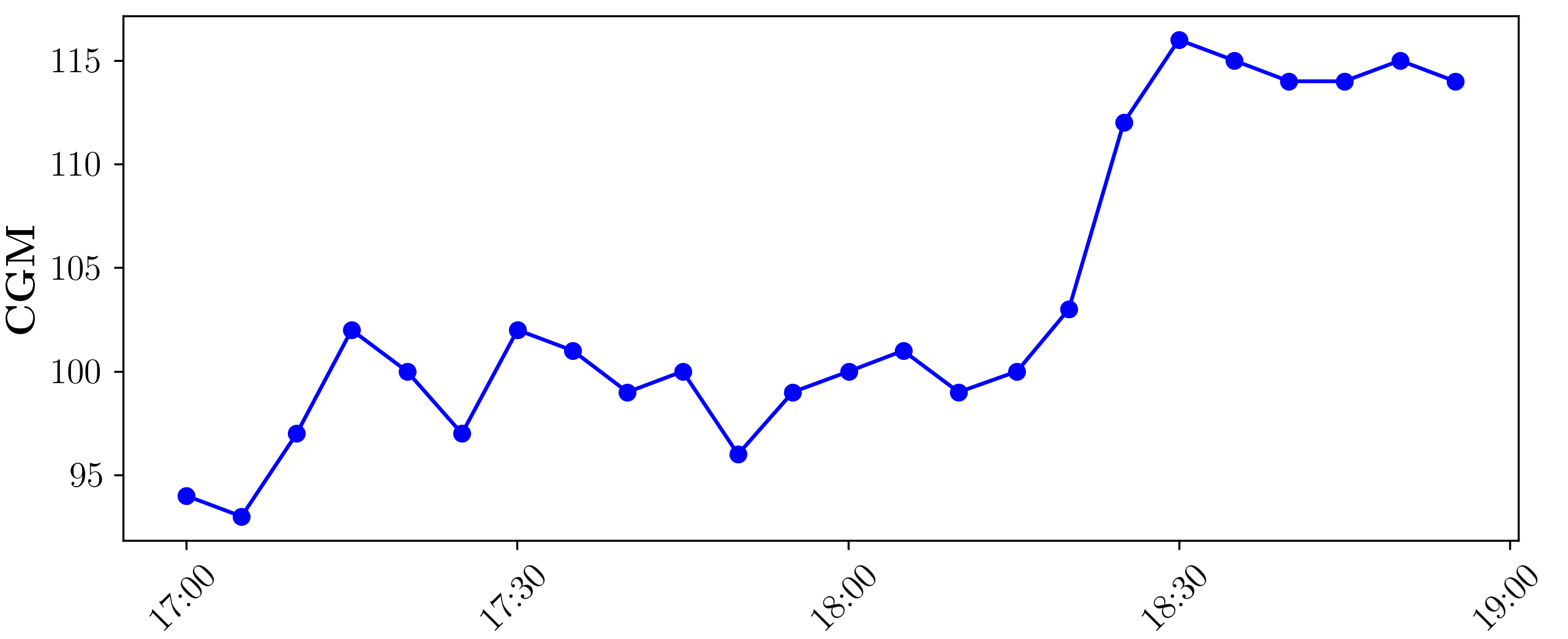}
\caption{This figure depicts the result of an individual consuming
a glucose tablet. They consumed the tablet at 18:03. We see a 
characteristic rapid rise in glucose readings startings at 18:10
as a result of consuming the glucose tab.}
\label{fig:tab}
\hrulefill
\end{figure}

\subsubsection{Consuming glucose tablets} Individuals with T1D often carry 
glucose tablets to rapidly raise their glucose readings back to stable 
levels when faced with danger of having too much insulin in their body 
\cite{glucos}. Thus, \system can ask individuals to consume glucose tablets 
as a liveness challenge. Consuming a glucose tablet causes a physiological
change in the individual, resulting in a rapid rise in their blood 
glucose which we can capture from their CGM readings. Figure \ref{fig:tab}
shows the rise in glucose resulting from one of the authors consuming 
a glucose tablet in our experiments. The author consumed a glucose
tablet at 18:03. Starting at 18:10, we see a characteristic rapid 
rise in glucose readings as a result of consuming the glucose tablet.
While we see a rise in glucose readings at other points in time, they
are not as distinct as the rise resulting from consuming the glucose
tablet.

However, since glucose tabs trigger a physiological response in an individual,
they could be unreliable or potentially endanger the individual. Individuals
could be reluctant to consume glucose tablets if they feel that their blood
glucose levels are already too high. Thus, we will not see the characteristic
rapid rise in glucose levels if individuals do not consume them. More 
importantly, individuals could be in danger of ketoacidosis resulting from
high blood glucose if forced to consume glucose tablets when their
glucose readings are already high. Thus, we next describe a safer and more
reliable liveness challenge that is not based in physiology but captures
errors in the functioning of CGMs.

\begin{figure}[t]
\centering
\includegraphics[width=\columnwidth]{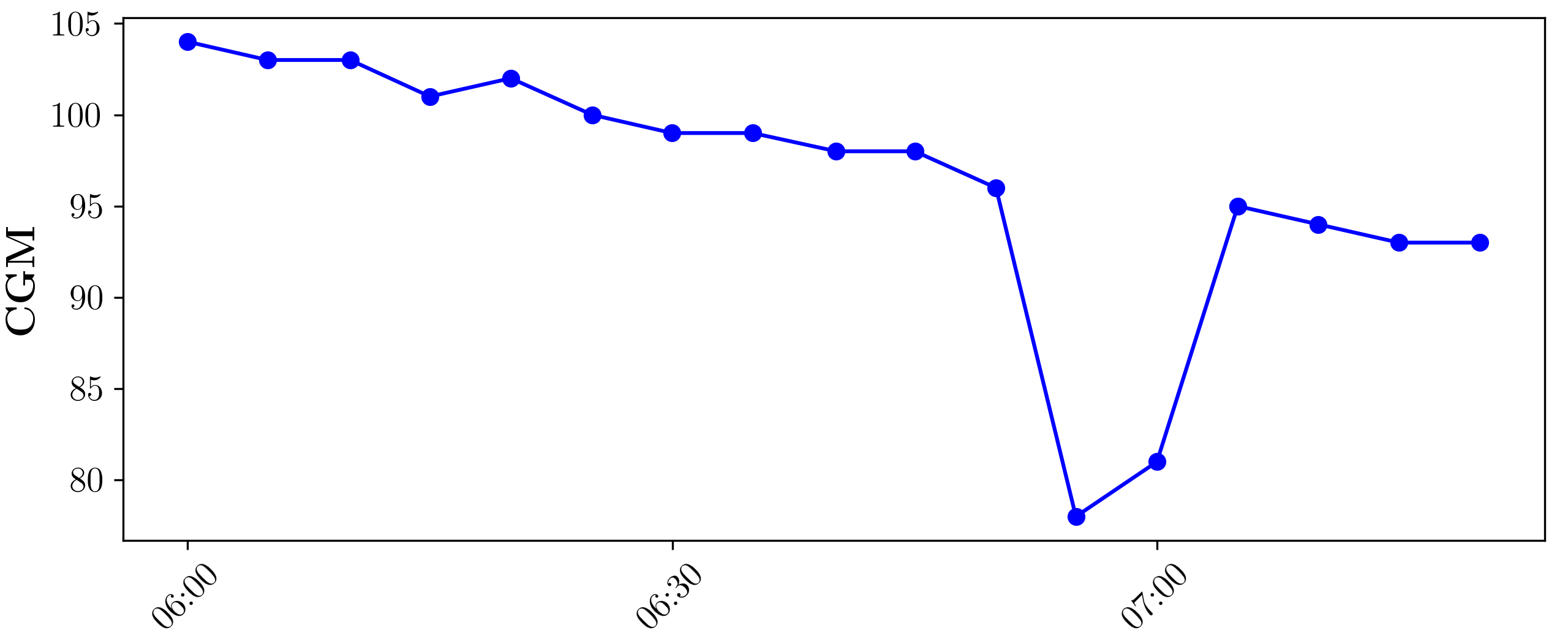}
\caption{This figure depicts a compression low on a Dexcom G7 CGM.
The 20 minute period between 06:50 and 07:10 marked by a steep drop
in glucose followed by recovery to roughly the same reading depicts
the compression low.}
\label{fig:low}
\hrulefill
\end{figure}
\subsubsection{Triggering Compression Lows}
Compression lows are a rapid drop followed by immediate recovery of 
glucose readings from the CGM  as a result of applying physical 
pressure on the CGM \cite{compression_low}. Compression lows do 
not correspond to an actual drop and rise in the amount of glucose 
in an individual's blood. They occur because of a drop in the volume 
of interstitial fluid available to the CGM \cite{compression_low_explanation}. 
Figure \ref{fig:low} shows a compression low we triggered on a Dexcom G7 
CGM in our experiments. One of the authors of our paper triggered
a compression low on their CGM at 06:45 which resulted in a steep
drop followed by recovery to roughly the same readings between 06:50
and 07:10.

The properties of compression lows make them ideal candidates
for our liveness challenge. First, they require little effort
from the users since users merely have to press their CGM against
their skin to trigger them. Second, \system can easily detect 
compression lows because of their characteristic steep drop
followed by recovery to the same reading within a short duration.
Finally, since the readings from compression lows do not reflect
the actual glucose concentration, \system can safely mask them
without affecting the T1D management capabilities of legitimate
apps. We evaluate the feasability of detecting compression lows
in Section \ref{sec:compression_eval}.

\subsection{Hardware fingerprints}
Researchers have extracted unique characteristics of device hardware 
emerging from process variation as the basis for fingerprints for
authentication \cite{cryptofp, demicpu, centauri} as well as physically
unclonable functions \cite{rowhammer_puf, pe_puf} for cryptography. 
Thus, the unique characteristics of CGMs and pumps also have the 
potential to offer hardware fingerprints for authentication. 
In Section \ref{sec:design}, we incorporated hardware characteristics 
of CGMs as part of glycemic fingerprint to uniquely identify individuals 
with T1D. In this section, we discuss the use of hardware characteristics 
to uniquely identify CGMs and pumps.

\subsubsection{Fingerprinting CGMs}
CGMs use electrical sensors to capture readings from an electrochemical
reaction to estimate the concentration of glucose in an individual 
\cite{cgm_calibration, cgm_calibration_overview}. Slight variations in 
sensor behavior resulting from inherent differences in sensor material 
can lead to inaccurate estimation of glucose.  CGMs are typically calibrated 
to account for these inaccuracies. Thus, reversing the effects of calibration 
could reveal the variations in these electrical sensors that could be used 
as a hardware fingerprint. To reverse the effects of calibration, we train 
models based on features presented by prior research to reverse the calibration 
of gyroscopes for fingerprinting \cite{sensorid}. We present results on 
uniquely identifying different CGMs for the same user in Section 
\ref{sec:hw_eval}.

\subsubsection{Fingerprinting insulin pumps}
Insulin pumps typically use stepper motors to drive insulin delivery 
\cite{pump_stepper, omnipod_pump}. Variations arising from the manufacture
of pumps could result in slight changes to the time taken to deliver 
insulin doses. Thus, calculating the precise time taken to deliver
insulin doses can serve as a side-channel to finerprint pumps. However,
measuring the time taken would require making modifications to the pump.
Thus, we leave the exploration of fingerprinting insulin pumps to
future research.

\section{Evaluation}
\label{sec:eval}
We answer the following questions with our evaluation:
(1) Can \system accurately identify individuals in the wild using their glycemic fingerprints? (2) Does \system's ML architecture contribute towards increasing fingerprint accuracy? (3) Are compression lows suitable candidates for liveness detection? (4) Can we identify CGMs using their hardware characteristics? (5) Is pairwise binary classification practical for extracting glycemic fingerprints? and (6) Which characteristics contribute towards the entropy and stability of glycemic fingerprints?

\subsection{Dataset description} We use a dataset of CGM readings and 
insulin doses among 355 different individuals using closed-loop automated 
insulin delivery systems to manage their T1D in the wild to evaluate 
glycemic fingerprints. We curated this dataset by combining data obtained 
from two different apps as well as data from a public dataset \cite{tslim}. 
Across the entire dataset, readings span a period of 3 years from 2018 to 2021.

These datasets do not capture ground-truth information about compression lows 
or the physical CGMs worn by individuals. We thus run experiments using Dexcom 
G7 sensors to evaluate compression lows and hardware fingerprints.

\begin{figure*}[t]
    \centering
    \small
    \begin{tabular}{|c|c|c|c|c|c|c|}
      \hline
      {\bf Model Type} & {Global decomposed} & {Physiological} & {Raw readings} & {Hardware} & {Behavioral} & {Combined channels}\\ 
      {} & {model} & {model} & {model} & {model} & {model} & {model}\\ \hline
      {\bf Accuracy} & {92.82\%} & {90.29\%} & {83.31\%} & {79.26\%} & {73.28\%} & {79.64\%}\\ \hline
    \end{tabular}
    \caption{Average test accuracy when employing different models to fingerprint individuals based on their glucose and insulin dynamics.}
    \label{fig:decomp_improvement}
    \hrulefill
\end{figure*}

\subsection{Can \system accurately identify individuals in the wild using their 
glycemic fingerprints?}
\label{sec:javelin_eval}
We train 355 different simple binary classification models (Section 
\ref{sec:ml_models}) capturing our decomposed ML architecture for each individual. 
We used readings corresponding to the first 85\% of data for each individual in 
our training set and the remaining in our test set. Since the binary classification
models take in 24 hours worth of CGM readings and insulin doses as input, we 
ensured that there was no overlap in these periods between the training set 
and the test set.

When training the model for a particular individual, we label 24 hour traces obtained 
from that individual as the positive class and 24 hour traces obtained from all other 
individuals as the negative class. We randomly shuffle traces in the negative class to 
ensure that negative traces are not dominated by a particular individual. We then discard
the required number of readings from the negative class to ensure class balance. We use
this procedure to create the training set and test set for each individual. We trained
neural networks with one-dimensional convolutional neural network layers (1D CNNs) and
fully connected layers in keras for all our models.

We first train independent binary classification models to identify each individual based 
on their behavioral characteristics, physiological characteristics, hardwrare characteristics
and raw readings respectively. Upon training these models, we removed their fully-connected
layers to have the output of the 1D CNN represent a fingerprint embedding of the respective
characteristics for each individual. We then concatenated the 4 fingerprint embeddings for
each individual and fed them through a fully connected binary classification model as our global
model. When training the global model, we froze the weights of the 1D CNN layers and 
only trained the fully-connected layers to prevent overfitting.

Across all 355 individuals, we report an average test accuracy of 92.82\% corresponding to a 
precision of 92.53\% and a recall of 92.88\%. These results show that individuals with
T1D in the wild can by identified with high accuracy. To provide some context on these
results, prior research proposing the use of brainwaves as a biometric for authentication
\cite{brainwave} report a test accuracy of 86\% among 52 individuals in a controlled setting.
Thus, \system reports higher accuracy amongst a larger set of individuals in the absence
of any control since we capture data from the wild.

\subsection{Does \system's ML architecture contribute towards increasing fingerprint accuracy?}
\label{sec:decomp_eval}
To evaluate the impact of our decomposed ML architecture on fingerprint accuracy, we compare its
fingerprint accuracy against the accuracy obtained when using models capturing behavioral features, 
physiological features, hardware features and raw readings respectively. We also compared the 
fingerprint accuracy of our ML architecture against a model that considers behavioral features, 
physiological features, hardware features and raw readings as independent channels for
time series classification. We followed identical protocols in terms of splitting the 
data between training and test set across all these models.

Figure \ref{fig:decomp_improvement} provides a summary of our comparison. From these results, we see that the global
model trained with our decomposed architecture attains the highest test accuracy across all 
individuals. Interestingly, we see that the model trained on physiological features also
attains high accuracy, but is still lower than the decomposed global model. Intuitively,
this makes sense since physiological features are less prone to rapid change when compared
to behavioral or hardware features for T1D thereby making them more stable. We confirm this
reasoning by quantifying stability in Section \ref{sec:entropy_stability}. We believe that
the decomposed global model has higher accuracy than the physiological model since the global
model can use other features to identify the same individual even in cases where their physiology
has changed. We suspect that the same argument does not hold for the combined model (using
different characteristics as independent time series channels) since the benefits from
capturing all characteristics is offset by an increase in the number of learned parameters
for this model, thereby causing it to overfit.

\subsection{Are compression lows suitable candidates for liveness detection?}
\label{sec:compression_eval}
In this section, we evaluate if we can reliably detect compression lows. 
Compression lows already satisfy certain properties such as being easy
to trigger and causing no harm to individuals. Thus, compression lows will
be suitable candidate4s for liveness detection if we can reliably detect them
from glucose readings.

Since datasets in the wild do not capture ground-truth information about compression low, 
we ran an evaluation to detect compression lows. One of the authors of this paper recorded 
glucose readings using a Dexcom G7 CGM over the course of one week from 24th July 2024 to 
31st July 2024. During this period, they intentionally triggered compression lows at 
specific points in time by pressing the CGM against their skin and recorded the time 
when they triggered them as ground-truth.

We implemented some simple rules to detect compression lows based on our 
observation that they typically manifest as a steep drop in glucose readings
followed by rapid recovery to roughly the same  before the drop in a relatively short
span of time. We evaluated this simple rule against all 20-minute intervals
from the aforementined CGM readings. We report that our rules detected
100\% of the triggered compression lows without incurring any false positives.
Being able to reliably detect compression lows makes them suitable candidates for
liveness challenges.

\subsection{Can we identify CGMs using their hardware characteristics?}
\label{sec:hw_eval}
In this section, we evaluate if we can use hardware fingerprints to identify
CGMs. Similar to the previous experiment, we run an in-lab evaluation where
one of the authors of this paper with T1D recorded readings from 17 different
Dexcom G7 CGMs over a course of 5 months from 17th February 2024 to August 15th
2024 as part of their T1D management. Across this period, they also recorded 
ground-truth of when they changed CGMs. 

We evaluate the ability to identify CGMs using their hardware characteristics
on this data. Similar to our setup in Section \ref{sec:javelin_eval}, we trained
17 different simple binary classification models on this data. We followed the 
same protocols in terms of splitting up the data between train and test sets.
Since we're specifically concerned with detecting devices based on hardware
characteristics, we extract features pertaining to hardware (Figure \ref{fig:feature_desc}
to train and test these models. We report an average test accuracy of 67\% across
all CGMs. This accuracy provides evidence of the presence of unique hardware
characteristics of CGMs that can be used to identify them.

\subsection{Is pairwise binary classification practical for extracting glycemic fingerprints?}
\label{sec:pairwise_eval}
As discussed in Section \ref{sec:ml_models}, using pairwise binary classification
models offers pragmatic advantages when deploying \system in the wild. It is
crucial to evaluate if a pairwise binary classification model can attain high fingerprint
accuracy in order to reap these benefits. 

Pairwise binary classification models take in a pair of traces as input and predict
if these traces have the same glycemic fingerprint or not. We were unable to train the
global model with our decomposed architecture without reliable ground-truth to train
a pairwise classification model to detect hardware fingerprints. Accordingly, we present
results on evaluating pairwise binary classification for physiological and behavioral 
features from the dataset in the wild and present results on pairwise binary 
classification for hardware features on CGMs in our lab (Section \ref{sec:hw_eval}).

Concretely, when using readings from 80\% of individuals (284) from the dataset in the wild
to train the pairwise classification model and evaluating the model on the remaining 20\%
of individuals (71), the model based on physiological features attains a test accuracy of 
80.8\%. This corresponds to a drop of 9.4\% when compared to simple binary classification
models trained with the same features. We believe this drop in accuracy is reasonable given
that the pairwise binary classification model attains the reported accuracy on a completely
disjoint set of individuals than those used in training. 

Importantly, we observed a rise in test accuracy to 85.6\% when training the model 
with readings from 90\% of individuals (319) and evaluating on the remaining 10\% of 
individuals (36). These results show that when trained on data from a larger set of 
individuals, the test accuracy is likely to keep increasing, thereby ensuring that the
pairwise binary classification model is practical for use with \system. We observed similar
trends with models trained on behavioral features and hardware features.

\subsection{Which characteristics contribute toward the entropy and stability of glycemic fingerprints?}
\label{sec:entropy_stability}
\system uses deep learning models to extract glycemic fingerprints that capture characteristics of 
an individual's behavior, physiology and hardware to identify them with high accuracy. In this section,
we seek to understand the contribution of these three classes of features towards high fingerprint accuracy
in terms of their entropy and stability.

To simplify entropy calculation, we computed the mean value of each feature for all individuals in the dataset
from the wild. We then calculated the Shannon entropy obtained in identifying them by grouping together the 
mean values of features belonging to each class. We then compare the entropy values for each feature class to 
determine the class that contributes the most in terms of entropy. With this approach, we observed that 
behavioral features had the highest entropy followed by hardware features and then physiological features.
This shows that there is most variation among the behavioral characteristics across all individuals.

To quantify stability, for each individual, we compute the mean dynamic time warping (DTW) value across
random 24 hour chunks of their feature values for each class of features. We repeat this calculation across
different individuals and take the resultant means for each class of features. We then compare the mean
DTW value between the different class of features to understand which class of features contribute towards
stability. We observed lowest DTW values (highest stability) for physiological features, followed by
hardware features and finally behavioral features. These results indicate that an individual's physiology
changes the least (remains the most stable) across all individuals.

From this analysis we see that different class of features are responsible for the entropy and stability
of glycemic fingerprints, with their combination resulting in high fingerprint accuracy.
\section{Discussion}
\label{sec:discussion}

\subsection{Privacy concerns}
In this section, we discuss potential privacy threats to individuals as a result
of using \system, and ways in which \system handles these threats.

\subsubsection{Apps inferring that users have T1D}
Apps can potentially infer which users have T1D based on which users
authenticate themselves using \system, thereby posing an immediate 
threat to privacy. OS vendors can easily mitigate this threat by incorporating \system along 
with other biometrics supported by the OS. For example, iOS already supports
Face ID and Touch ID for biometric authentication \cite{ios_biometric}. 
iOS can simply add \system as another biometric and hide which biometric 
was used  to authenticate the user when issuing tokens to apps.

\subsubsection{Apps abusing \system for cross-app tracking}
The uniqueness and stability of glycemic fingerprints poses the
threat of cross-app tracking. Apps with access to CGM readings
and insulin doses can potentially collude to identify users
across apps using glycemic fingerprints \cite{cross_app_tracking, 
aragorn}. Broadly, we note that this threat is not specific to glycemic fingerprints 
and also applies for any health related information captured on an
individual's mobile phone. With the interest of preserving privacy, 
Apple's HealthKit API \cite{healthkit} that allows apps to access 
health information (from medical devices such as CGMs and pumps), 
enforces strict policies on what apps can infer from this information. Thus, 
apps that indulge in cross-app tracking using any form of health data,
including glycemic fingerprints would be in violation of Apple's policy,
leading to legal consequences if they are caught. The equivalent Google 
Fit API on Android also enforces a similarly strict privacy policy.

One way to limit cross-app tracking using glycemic fingerprints would be
to limit or block network access to apps that access subcutaneous medical 
devices. Only a small number of T1D management apps exist currently and
most of them do not require network access for their operation. Common T1D 
management apps include exercise apps that allow users to track their 
glucose levels during workout \cite{fitbit_glucose} and apps to alert 
users when their glucose levels reach dangerous values \cite{dexcom_alerts}. 
These apps merely read data from medical devices and communicate with the user.
Thus, the functionality of such apps would not be affected by if they were
unable to make network calls. Apps for automated insulin delivery
will need to make network requests when they seek to update their 
closed-loop algorithms on an individual's phone. However, changing
closed-loop algorithms is rare, and thus these apps can also function
with limited network access.

\subsection{Extending \system to the general population}
The general population of individuals including individuals with
Type-2 Diabetes (T2D) do not use insulin pumps since they have functioning
pancreas. However, both groups of individuals have been shown to use 
CGMs \cite{t2d_cgm, general_cgm}. Studies have shown the individuals with
T2D use CGMs to better understand their glycemic control and to take
corrective action when in danger of their blood glucose values going
too high or too low \cite{journal_glycemic_targets}. The general
population of individuals who don't have diabetes use CGMs for early
detection of diabetes, lifestyle and health optimization among fitness
enthusiasts etc. 

As CGM technologies continue to be adopted by the general population,
they can also draw some of the security benefits offered by \system.
In context of authentication, we can model hardware characteristics 
as well as certain behavioral characteristics (Time-In-Range, Time-Above-Range 
and Time-Below Range) for these users since these characteristics do not
depend on the ability to inject insulin. Being unable to capture the 
insulin action among these individuals could lead to lower entropy of 
their glycemic fingerprints. However, we can boost the entropy by
combining their glycemic fingerprints with other fingerprints
extracted from their wearables \cite{cryptofp}. For example, for more
entropy, their glycemic fingerprints can be combined with fingerprints 
pertaining to their heart rate which can be extracted from their 
smartwatch \cite{apple_watch_heart_rate, pixel_watch_heart_rate}.

The general population can benefit from other security mechanisms
such as compression lows for liveness detection and hardware 
fingerprints of CGMs since these mechanisms emerge as a consequence
of CGM errors and are not tied to physiology.

\subsection{\system versus FaceID and TouchID}
\system offers stronger security while requiring lesser effort
for authentication when compared to existing biometrics
systems such as FaceID and TouchID. 

\system's glycemic fingerprints essentially capture the pancreas' 
view of an individual. Currently, the only reliable avanue to extract 
the internal mechanisms captured by glycemic fingerprints is through 
subcutaneous medical devices, thereby limiting the number of avenues 
through which these fingerprints can be leaked or stolen. In contrast, 
a number of avenues exist to capture an individual's face or their 
physical fingerprint, thereby  making FaceID and TouchID less secure 
than \system. 

\system also requires lesser effort from individuals for authentication
when compared to FaceID and ToucID. When an individual seeks to 
authenticate themselves with an app running on any given device, 
they necessarily have to interact with their mobile phone to use 
both FaceID and TouchID. In contrast, when authenticating themselves 
on any device, \system only requires individuals to ensure that they
wear their medical devices and pair them with their phone. Individuals
with T1D would do this anyway for T1D management, resulting in them
incurring zero additional effort to authenticate using \system.
\section{Related Work}
\label{sec:related_work}
In addition to security mechanisms pertaining to captchas for individuals with
visual impairments \cite{webally, audio_captcha, usable_audio_captcha}, 
researchers have also explored mechanisms for individuals with visual
impairments to authenticate themselves \cite{passchords, touchin}. These works
explore the use of touch interfaces to aid individuals with authentication.
They broadly differ from \system in that they do not incorporate biometrics
and that they require specific actions from individuals to ensure security.
Researchers have also explored ways to address the privacy concerns of individuals
with visual impairments \cite{visual_impairment_privacy}. Researchers have also 
explored challenges with authentication with other disabilities pertaining to 
dexterity \cite{noseprint, motor_impairments}, hearing \cite{hearing}, 
cognitive impairments \cite{cognitive_experience, mild_cognitive} etc.

Researchers have also explored several novel schemes for liveness detection 
\cite{flash_liveness, facelip, livearray}. FaceLip \cite{facelip} captures lip
movement patterns from acoustic signals and uses their uniqueness for face liveness
detection. LiveArray \cite{livearray} proposes a privacy-preserving microphone based
liveness detection system to thwart voice spoofing attacks against smart speakers.
\section{Conclusion}
\label{sec:conclusion}

\system takes a step towards a more inclusive and effortless security system 
for people living with disabilities. We showed how using the subcutaneous 
medical devices that people living with T1D already wear can make 
authentication zero effort. Our work challenged the traditional goal for 
accessibility and security of equivalence, and instead showed how we can 
\emph{improve} security for individuals living with disabilities relative to 
their healthy peers. Although \system focuses on people living with T1D, it 
sets the precedent for further explorations that look for opportunities to 
make computer systems more secure for people living with disabilities. 
\bibliographystyle{plain}
\bibliography{paper.bib}
\end{document}